\documentclass[aps,prl,reprint,superscriptaddress,floatfix]{revtex4-2}

\usepackage{amsmath,amssymb,amsfonts}
\usepackage{graphicx}
\usepackage{xcolor,placeins}
\usepackage{hyperref}
\hypersetup{hidelinks,pdftitle={Node-Sensitive Decay Hierarchies in an All-Charm Tetraquark Radial Family},
  pdfauthor={Bing-Dong Wan and Sheng-Qi Zhang}}
\allowdisplaybreaks[1]
\graphicspath{{./}}
\DeclareGraphicsExtensions{.pdf,.eps}

\begin{document}

\title{Node-Sensitive Decay Hierarchies in an All-Charm Tetraquark Radial Family}

\author{Bing-Dong Wan}
\email{wanbd@lnnu.edu.cn}
\affiliation{School of Physics and Electronic Technology, Liaoning Normal University, Dalian 116029, China}
\affiliation{Center for Theoretical and Experimental High Energy Physics, Liaoning Normal University, Dalian 116029, China}

\author{Sheng-Qi Zhang}
\email{shqzhang@pku.edu.cn}
\affiliation{Center for High Energy Physics, Peking University, Beijing 100871, China}

\date[]{}

\begin{abstract}
Radial-node interference can drive opposite decay patterns in radially excited all-charm tetraquarks with nearly identical mass spectra. A natural setting for this effect is provided by the three all-charm structures observed by CMS, which are consistent with a common $2^{++}$ assignment and may constitute the $2S$--$4S$ members of a radial tetraquark family. Two Cornell Hamiltonians yield closely matched radial spectra, with their anchored $3S$--$5S$ masses differing by at most $16~\mathrm{MeV}$. Yet from $4S$ to the extrapolated $5S$ state, the $J/\psi\psi(2S)$ decay strength relative to $J/\psi J/\psi$ increases in one model but decreases in the other. These opposite trends arise even with the same Gaussian decay kernel because contributions from opposite sides of the radial nodes cancel to different degrees in the two channels. A joint analysis of the two decay channels could therefore reveal differences in radial structure that the mass spectrum alone cannot resolve.
\end{abstract}

\maketitle

The observation by the LHCb Collaboration of the $X(6900)$ structure in the di-$J/\psi$ spectrum brought fully charmed spectroscopy into the experimental arena~\cite{LHCb:2020bwg}. The CMS Collaboration subsequently established a richer pattern, reporting the $X(6600)$, $X(6900)$, and $X(7100)$ structures, with angular analyses favoring a common $2^{++}$ assignment~\cite{CMS:2026tiu,CMS:2025fpt,Wang:2026zpw}. Their approximately linear mass-squared trajectory suggests that they may form a radial family of compact tetraquark states, although alternative dynamical explanations based on threshold effects and rescattering remain viable~\cite{Dong:2021lkh,Zhuang:2021pci}. If these structures are radial excitations, does their regular mass pattern imply an equally regular hierarchy of decay strengths across different channels?

In a potential description, assigning the three peaks to consecutive $S$-wave levels implies that each successive wave function has one additional radial node. The wave function changes sign across each node, so contributions from adjacent radial intervals can cancel in the decay amplitude. The extent of this cancellation depends on where the nodes lie within the region sampled by the final state. A familiar consequence is the suppression of an individual channel, as in the recently studied decay $\psi(4040)\to D\bar D$~\cite{Wan:2026eek}.

Much of the work on fully charmed tetraquarks has focused on their spectra~\cite{Liu:2019zoy,Chen:2022asf,Wan:2020fsk,Lu:2020cns,liu:2020eha,Liu:2021rtn,Zhao:2020jvl,Guo:2020pvt,Wang:2022yes,Yu:2022lak,Tang:2024zvf,Bai:2026atm,Li:2025vbd,Li:2025ftn}, production and decays~\cite{Liu:2025mxv,Zhu:2020xni,Chen:2020xwe,Feng:2023ghc,Belov:2024qyi}. How the relative strengths of two decay channels evolve from one radial excitation to the next has received less attention. The structures observed by ATLAS in the $J/\psi\psi(2S)$ spectrum~\cite{ATLAS:2023bft,ATLAS:2025nsd} suggest a particularly useful comparison with the di-$J/\psi$ channel. Replacing one $J/\psi$ in the pair by a $\psi(2S)$ introduces a node in the final-state wave function and changes the recoil momentum. The two channels thus probe the positive and negative lobes of the same parent with different weights.

We find that even with the same Gaussian decay kernel, two Cornell Hamiltonians yielding closely matched spectra predict opposite trends in the ratio of squared couplings to $J/\psi\psi(2S)$ and $J/\psi J/\psi$. We trace the difference to interference among radial lobes and show how, under factorization, it could be probed through a double ratio of pole couplings.

\begin{figure*}[t]
\centering
\includegraphics[width=0.96\textwidth]{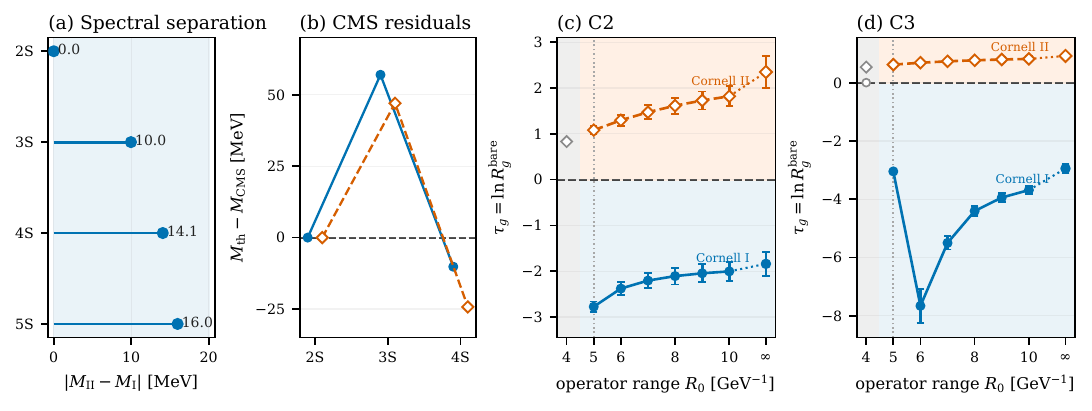}
\caption{Closely matched candidate spectra support opposite cross-channel coupling hierarchies under the same sampled Gaussian kernels. (a) Absolute Cornell Model II--Model I mass separation after the common anchor $M_{2S}^{\rm th}=M_{X(6600)}$; the largest separation through $5S$ is 16.0~MeV. (b) Signed residuals $M^{\rm th}-M^{\rm CMS}$ from the three CMS candidate masses; the RMS values are 33.4 and 30.6~MeV, not likelihood-fit measures. (c),(d) The C2 and C3 hierarchy discriminators $\tau_g(R_0)$ for the common finite-range Gaussian kernel family and the identity-kernel limit ($\infty$). Both regulated Cornell potentials $V(r)=-\kappa/\bar r+\sigma\bar r+V_0$ satisfy $V''(r)<0$ for $r\geq0.05~\mathrm{GeV}^{-1}$. Error bars are scrambled-Sobol numerical standard errors, not physical confidence intervals, and the panel ranges differ. Gray points at $R_0=4~\mathrm{GeV}^{-1}$ show the shorter-range comparison.}
\label{fig:prediction}
\end{figure*}

We adopt the tetraquark radial assignment $X(6600)\leftrightarrow2S$, $X(6900)\leftrightarrow3S$, and $X(7100)\leftrightarrow4S$, and denote the extrapolated next radial level by $5S$. We model the relative $cc$--$\bar c\bar c$ motion by a Cornell Schr\"odinger equation~\cite{Eichten:1978tg,Eichten:1979ms,Godfrey:1985xj,Eichten:1994gt}; the parameter grid and scan ranges are given in the Supplemental Material~\cite{SupplementalMaterial}. The additive offset is adjusted to anchor the tetraquark $2S$ mass to $X(6600)$.
The explicit radial equation and mass reconstruction are
\begin{align}
\left[-\frac{1}{2\mu}\frac{d^2}{dr^2}-\frac{\kappa}{\bar r}+\sigma\bar r\right]u_n(r)&=\epsilon_n u_n(r),\nonumber\\
M_n^{\rm th}&=2m_D+\epsilon_n+V_0.
\label{eq:cornell}
\end{align}
Here $r=|\mathbf R|$ is the relative $cc$--$\bar c\bar c$ radius, $u_n(r)$ is the reduced radial wave function of radial level $n$, and $\epsilon_n$ is its relative-motion eigenvalue. The regulated Cornell potential is $V(r)=-\kappa/\bar r+\sigma\bar r+V_0$, where $\bar r=\sqrt{r^2+r_s^2}$ with $r_s=0.03~\mathrm{GeV}^{-1}$ is the numerical short-distance regulator. The remaining parameters are the effective $cc$ diquark mass $m_D$, reduced mass $\mu=m_D/2$, Coulomb strength $\kappa$, string tension $\sigma$, and additive offset $V_0$. For the adopted assignment, the quoted root-mean-square mass residual is
\begin{equation}
{\rm RMS}=\left[\frac{1}{3}\sum_{i=1}^{3}\left(M_{n_i}^{\rm th}-M_i^{\rm CMS}\right)^2\right]^{1/2}.
\label{eq:massrms}
\end{equation}
Here $M_{n_i}^{\rm th}$ is the model mass $M_n^{\rm th}$ evaluated at the level $n=n_i$, while $M_i^{\rm CMS}$ is the fitted mass of the $i$th structure in the order $X(6600)$, $X(6900)$, and $X(7100)$. Because $V_0$ is fixed to the lowest candidate at each point, the RMS primarily measures the two higher spacings and is not a likelihood-fit measure. We call a point mass-compatible when ${\rm RMS}<80~\mathrm{MeV}$; this is an adopted tolerance rather than a statistically derived confidence boundary. The adopted $2S$--$3S$--$4S$ assignment reproduces the CMS spacings substantially better than the alternative $1S$--$2S$--$3S$ assignment; full scan distributions are given in the Supplemental Material~\cite{SupplementalMaterial}.

We denote the two representative Cornell models by $H_{\rm I}$ and $H_{\rm II}$. Model I has $(m_D,\kappa,\sigma)=(3.15~\mathrm{GeV},0.45,0.14~\mathrm{GeV}^2)$, while Model II has $(m_D,\kappa,\sigma)=(3.05~\mathrm{GeV},0.35,0.14~\mathrm{GeV}^2)$. Their RMS values are 33.42 and 30.55~MeV, respectively, so both satisfy the mass-compatible criterion. After anchoring the $2S$ level, their predicted $3S$, $4S$, and $5S$ masses differ by only $10.0$, $14.1$, and $16.0$~MeV. Both potentials also satisfy $V''(r)<0$ for $r\geq0.05~\mathrm{GeV}^{-1}$ on the numerical grid. Model II is chosen to expose this contrast under the same mass-compatibility, concavity, and numerical-resolution requirements, rather than as a likelihood best fit. For the final-state charmonia, we use two alternative Cornell parameter sets, labeled C2 and C3. Each set generates both the $J/\psi(1S)$ and $\psi(2S)$ radial wave functions from the same charmonium Hamiltonian. The corresponding parameters are $(m_c,\kappa_c,\sigma_c)=(1.48~\mathrm{GeV},0.49,0.17~\mathrm{GeV}^2)$ for C2 and $(1.50~\mathrm{GeV},0.52,0.18~\mathrm{GeV}^2)$ for C3. Their calculated $\psi(2S)-J/\psi$ splittings differ from experiment by 13 and 14~MeV, respectively.

The decay amplitude for an all-charm tetraquark $T_{4c}$ into two vector charmonia $V_1,V_2\in\{J/\psi,\psi(2S)\}$ is described by a recoil-corrected four-body Jacobi rearrangement overlap. Labeling the two charm quarks by $1,2$ and the two antiquarks by $3,4$, we use
\begin{equation}
\boldsymbol\rho=\mathbf r_1-\mathbf r_2,\qquad
\boldsymbol\lambda=\mathbf r_3-\mathbf r_4,\qquad
\mathbf R=\frac{\mathbf r_1+\mathbf r_2-\mathbf r_3-\mathbf r_4}{2}.
\label{eq:jacobi}
\end{equation}
The normalized initial-state spatial wave function is $\Psi_n=\phi_{cc}(\rho)\phi_{\bar c\bar c}(\lambda)\Phi_n(R)$, where $\phi_{cc}$ and $\phi_{\bar c\bar c}$ are the common internal diquark and antidiquark wave functions and $\Phi_n(R)$ is the relative radial function obtained from $u_n(R)$. The index $n$ labels the tetraquark radial excitation and $\alpha$ the final channel. For the two rearrangement topologies $t=(13)(24)$ and $(14)(23)$, let $\phi_B^t$ and $\phi_C^t$ denote the normalized final-state charmonium wave functions generated by C2 or C3, and define $R_{BC}^t=|\mathbf R_{BC}^t|$. The spatial overlap entering the decay amplitude is then
\begin{equation}
\begin{aligned}
I_{n\alpha}^{(\ell)}(p_{n\alpha};R_0)&=\sum_{t=(13)(24),(14)(23)}\int d^3\!\rho\,d^3\!\lambda\,d^3\!R\;\Psi_n T_{R_0}(R) \\
&\quad\times\phi_B^t\phi_C^t j_\ell(p_{n\alpha}R_{BC}^t).
\end{aligned}
\label{eq:overlap}
\end{equation}
Here $p_{n\alpha}$ is the on-shell two-body momentum for radial level $n$ in channel $\alpha$, and $j_\ell$ is the spherical Bessel function associated with the relative orbital angular momentum $\ell$ of the two final charmonia. We sample the finite-range Gaussian kernel family $T_{R_0}(R)=\exp[-R^2/(2R_0^2)]$ for $R_0\in\{5,6,7,8,9,10\}~\mathrm{GeV}^{-1}$, with $T_{\infty}(R)=1$ defining the identity-kernel limit. The same kernel is used for both Hamiltonians, all radial levels, and both final channels. The two rearrangement coordinates are $\mathbf R_{BC}^{(13)(24)}=(\boldsymbol\rho+\boldsymbol\lambda)/2$ and $\mathbf R_{BC}^{(14)(23)}=(\boldsymbol\rho-\boldsymbol\lambda)/2$. The two rearrangement contributions enter with a constructive relative sign, as derived in the End Matter. An overlap is regarded as numerically resolved when ${\rm SNR}_{n\alpha}^{(\ell)}\equiv |I_{n\alpha}^{(\ell)}|/\delta I_{n\alpha}^{(\ell)}>3$; otherwise, ratios containing that overlap are not reported. Here $\delta I_{n\alpha}^{(\ell)}$ is the numerical standard error estimated from independently scrambled Sobol samples and does not represent a physical uncertainty. The recoil momenta are evaluated at the common candidate mass $M_{4S}=7.173~\mathrm{GeV}$ and at the $5S$ mass predicted by each Hamiltonian. A representative signed integrand and its cumulative integral, illustrating the node-induced cancellations, are provided in the Supplemental Material~\cite{SupplementalMaterial}.

\begin{figure*}[t]
\centering
\includegraphics[width=\textwidth]{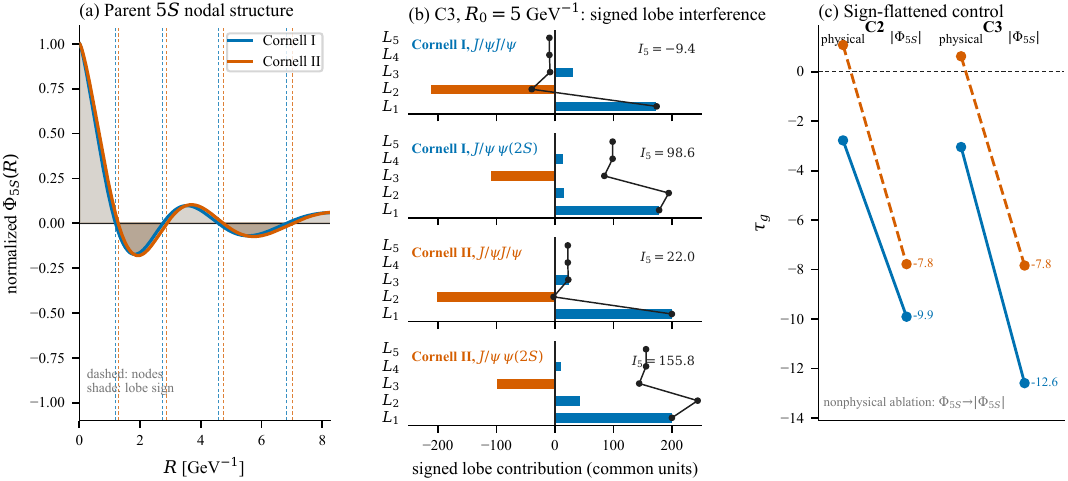}
\caption{Representative node-resolved mechanism at $R_0=5~\mathrm{GeV}^{-1}$. (a) Normalized initial-state radial functions $\Phi_{5S}(R)$ for Cornell Models I and II; dashed lines mark their nodes and shading encodes lobe sign. (b) C3 signed lobe contributions $I_{5\alpha}^{(h,j)}$ for the $J/\psi J/\psi$ and $J/\psi\psi(2S)$ channels. All five node-delimited lobes are retained; the fifth radial-lobe contribution is numerically negligible ($0.00$ at the displayed precision). Blue and vermilion bars are positive and negative contributions; black polylines give successive partial sums and the final labels give $I_{5\alpha}$. The common numerical normalization cancels from all quoted ratios. (c) The C2 and C3 hierarchy discriminators compared with the sign-removal test using $|\Phi_{5S}|$; blue solid and vermilion dashed trajectories denote Cornell Models I and II, respectively. Both Cornell Model II $\tau_g>0$ orderings disappear when the sign structure of the initial-state radial function is removed. This nonphysical comparison is not a new wave function or a decay prediction.}
\label{fig:node_mechanism}
\end{figure*}

For the finite-range Gaussian kernel family, the rearrangement kernel is rotationally scalar, spin independent, and proportional to the identity in constituent-spin space, so total quark spin is conserved and the principal calculation uses the final ${}^5S_2$ partial wave with $S_f=2$ and $\ell=0$. We define $a\equiv J/\psi\psi(2S)$ and $b\equiv J/\psi J/\psi$, and abbreviate the on-shell overlap by $I_{n\alpha}(R_0)\equiv I_{n\alpha}^{(0)}(p_{n\alpha};R_0)$. The double ratio asks how the relative $a/b$ coupling weight changes from the candidate $4S$ state to the extrapolated $5S$ state. Let $K_{n\alpha}$ collect the channel normalization, color--spin recoupling, and short-distance factors not contained in the spatial overlap, so that $|g_{n\alpha}^{\rm bare}|^2=K_{n\alpha}|I_{n\alpha}(R_0)|^2$. Under the stated factorization $K_{4\alpha}=K_{5\alpha}\equiv K_\alpha$ for each channel,
\begin{equation}
\begin{aligned}
R_g^{\rm bare}(R_0)&\equiv
\frac{|g^{\rm bare}_{5a}|^2/|g^{\rm bare}_{5b}|^2}
{|g^{\rm bare}_{4a}|^2/|g^{\rm bare}_{4b}|^2}\\
&=\frac{|I_{5a}(R_0)|^2/|I_{5b}(R_0)|^2}
{|I_{4a}(R_0)|^2/|I_{4b}(R_0)|^2}.
\end{aligned}
\label{eq:Rg}
\end{equation}
The factors $K_a$ and $K_b$ cancel separately. The sign of $\tau_g\equiv\ln R_g^{\rm bare}$ then indicates whether the relative $J/\psi\psi(2S)$ coupling strength increases ($\tau_g>0$) or decreases ($\tau_g<0$) from $4S$ to $5S$. The corresponding width-level double ratio is
\begin{equation}
R_\Gamma\equiv\frac{\Gamma_{5a}/\Gamma_{4a}}{\Gamma_{5b}/\Gamma_{4b}}=D_{\rm ps}R_g^{\rm bare},
\qquad D_{\rm ps}\equiv\frac{p_{5a}/p_{4a}}{p_{5b}/p_{4b}},
\end{equation}
where $D_{\rm ps}=1.130$ for Model~I and $1.122$ for Model~II in the adopted two-body $S$-wave normalization.

The Supplemental Material discusses the allowed partial waves through $\ell=2$ and the sensitivity to relaxing the assumption $K_{4\alpha}=K_{5\alpha}$~\cite{SupplementalMaterial}.

With the same operator used for both Hamiltonians and both channels, $H_{\rm I}$ and $H_{\rm II}$ remain on opposite sides of $R_g^{\rm bare}=1$ (equivalently, $\tau_g=0$) for both C2 and C3, at every sampled integer $R_0=5$--$10~\mathrm{GeV}^{-1}$ and in the identity-kernel limit, as shown in Fig.~\ref{fig:prediction}. At $R_0=4~\mathrm{GeV}^{-1}$ the sign of $\tau_g$ for Model~I with C3 is numerically unresolved. The interval $R_0=5$--$10~\mathrm{GeV}^{-1}$ corresponds to approximately 0.99--1.97~fm and is used as a phenomenological range test rather than as a QCD-derived transition-operator scale.

The origin of the contrast is particularly clear for C3 at $R_0=5~\mathrm{GeV}^{-1}$. From $4S$ to $5S$, the squared $J/\psi\psi(2S)$ coupling falls to $0.1816$ and $0.2423$ of its $4S$ value in Models~I and II, respectively. The corresponding factors for $J/\psi J/\psi$ are $3.8133$ and $0.1302$, giving $R_g^{\rm bare}=0.0476$ and $1.8617$~\cite{SupplementalMaterial}. The relative enhancement of $J/\psi\psi(2S)$ in Model~II thus reflects the stronger suppression of $J/\psi J/\psi$.

To see how these cancellations arise, we separate the contributions of successive radial lobes. A radial $5S$ function has four finite nodes and hence five radial lobes. For Hamiltonian $h\in\{{\rm I},{\rm II}\}$, denote its node boundaries by $r_j^{(h)}$, with $r_0^{(h)}=0$ and $r_5^{(h)}=\infty$. We partition the overlap at the four $5S$ nodes:
\begin{equation}
 \begin{aligned}
 I_{5\alpha}^{(h)}(R_0)&=\sum_{j=0}^{4} I_{5\alpha}^{(h,j)}(R_0),\\
 I_{5\alpha}^{(h,j)}(R_0)&=\int_{r_j^{(h)}}^{r_{j+1}^{(h)}} dR\,\mathcal I_{5\alpha}^{(h)}(R;R_0),
 \end{aligned}
\label{eq:node_decomposition}
\end{equation}
where $\mathcal I_{5\alpha}^{(h)}(R;R_0)$ is the signed one-dimensional radial density obtained from Eq.~\eqref{eq:overlap} after integrating the internal coordinates and angular variables. It includes the final-state wave functions, recoil factor, and both rearrangement topologies. Figure~\ref{fig:node_mechanism} shows the result for C3. In the common arbitrary overlap normalization and phase convention $\Phi_{5S}(0)>0$, the first two $J/\psi J/\psi$ lobes are $173.98$ and $-213.62$ for Model I, but $199.94$ and $-202.37$ for Model II; after all lobes are included, the totals are $-9.42$ and $21.97$. In $J/\psi\psi(2S)$, by contrast, the first two lobes add in both models. The overall signs depend on the phase convention, while the magnitudes left after cancellation enter Eq.~\eqref{eq:Rg}.

The role of the initial-state radial sign structure is tested with a sign-removal diagnostic. In this deliberately nonphysical modified-wave-function calculation, only $\Phi_{5S}(R)$ is replaced by $|\Phi_{5S}(R)|$, while its nodes and absolute profile are retained together with the same final-state wave functions, recoil factors, operator, and $4S$ overlaps. As shown in Fig.~\ref{fig:node_mechanism}(c), the C2 values of $\tau_g$ for (Cornell Model I, Cornell Model II) change from $(-2.776,+1.079)$ to $(-9.901,-7.776)$, while the corresponding C3 values change from $(-3.045,+0.622)$ to $(-12.585,-7.833)$. All constituent overlaps entering these modified $\tau_g$ values satisfy the same numerical-resolution criterion. Since $|\Phi_{5S}|$ is not a physical eigenstate, this diagnostic is not a decay prediction. In this representative case, removing the initial-state sign alternation eliminates the opposite ordering, showing that the two final states, together with their different recoil momenta, weight the interfering radial lobes differently.

The dependence on the decay operator can be isolated by changing its radial profile at fixed rms radius. Replacing the Gaussian by an exponential with the same rms radius gives $R_g^{\rm bare}>1$ in \emph{both} models at all six matched ranges for C2 and C3~\cite{SupplementalMaterial}. More complete four-body Hamiltonians~\cite{Lu:2020cns,liu:2020eha} may also shift the node locations.

\textbf{Experimental implication.} The experimentally relevant quantity is the pole-coupling double ratio of the candidate $4S$ state and the extrapolated next candidate,
\begin{equation}
R_g^{\rm pole}=\frac{|g^{\rm pole}_{5a}|^2/|g^{\rm pole}_{4a}|^2}{|g^{\rm pole}_{5b}|^2/|g^{\rm pole}_{4b}|^2},
\label{eq:Rgexp}
\end{equation}
where $a=J/\psi\psi(2S)$ and $b=J/\psi J/\psi$. Extracting this quantity requires a simultaneous coherent amplitude analysis of both channels rather than a comparison of peak heights or integrated yields. Let $T_{\alpha\beta}(s)\simeq g^{\rm pole}_{n\alpha}g^{\rm pole}_{n\beta}/(s-s_{p,n})$ near pole $s_{p,n}$, where $\alpha$ denotes the observed final channel, $\beta$ the entrance or production channel, and $s$ the invariant mass squared. In the rank-one factorized limit, $g_{n\alpha}^{\rm pole}=Z_n^{1/2}g_{n\alpha}^{\rm bare}$ with one common $Z_n$ for every channel of state $n$, and $Z_4$ and $Z_5$ cancel separately in Eq.~\eqref{eq:Rgexp}. A state-dependent production factor shared by the two final channels also cancels, whereas independent channel--state production factors generate an exact rescaling degeneracy. The joint fit must exclude that degeneracy while treating shared pole positions, efficiencies, backgrounds, and interference phases coherently.

The representative $5S$ masses, 7.3767~GeV for $H_{\rm II}$ and 7.3927~GeV for $H_{\rm I}$, lie near the $\psi(2S)\psi(2S)$ threshold at $7.372$~GeV. Continuum effects may therefore shift the physical pole and residue; nonfactorizing vertices, energy-dependent numerators, and multistate mixing can also invalidate the common-factor relation. Consequently, values of the extracted ratio below or above unity would correspond to the $H_{\rm I}$ or $H_{\rm II}$ ordering only for the Gaussian kernels and factorization assumptions specified above. The currently available public spectra are insufficient to provide the required channel-correlated pole information.

In summary, two closely matched Cornell spectra exhibit opposite radial evolution of the cross-channel coupling ratio under the same sampled Gaussian kernels. The node-resolved decomposition and initial-state sign-removal diagnostic trace this contrast to interference among radial lobes. The contrast disappears for exponential kernels matched in rms radius. Under factorized dressing and production, the pole-coupling double ratio could therefore test the two wave functions for a given decay operator.

\vspace{0.3cm}
\noindent\textbf{Acknowledgments.}---This work was supported by National Natural Science Foundation of China (NSFC) Grants Nos.~12575106 and 12547114. The authors used ChatGPT (v5.6, v6.3) and Aether (v0.72) for manuscript revision and limited assistance with numerical code, figures, and reproducibility checks. The authors specified the physical assumptions and validation criteria, reviewed all outputs, and take full responsibility for the work.

\vspace{0.3cm}
\noindent\textbf{Data and code availability.}---Numerical code, parameter sets, wave functions, fixed scan tables, and reproduction instructions are supplied in the versioned ancillary package and hosted in the public repository~\cite{AncillaryRepository}. Public CMS HEPData inputs are identified by their persistent record~\cite{HEPDataCMS}; source records and checksums for all third-party data are documented in the repository.

\section*{End Matter}

\paragraph{Topology sign.}
Let $|C\rangle=|[cc]_{\bar{\mathbf 3}_c}[\bar c\bar c]_{\mathbf 3_c}\rangle$ denote the color-singlet diquark--antidiquark state, and let $|1_{ij}\rangle$ denote a color-singlet quark--antiquark pair formed from constituents $i$ and $j$. The color recouplings to the two meson pairings obey
\begin{equation}
\langle 1_{13}1_{24}|C\rangle=\frac{1}{\sqrt3},\qquad
\langle 1_{14}1_{23}|C\rangle=-\frac{1}{\sqrt3}.
\end{equation}
The crossed pairing carries an additional minus sign from fermion exchange, while the $S=2$ spin recoupling is unity. The color and exchange signs therefore cancel, giving the constructive physical combination $I_{\rm spatial}^{\rm eff}=I_{13,24}+I_{14,23}$. Independently, the two spatial integrals are equal under the change of variables $\boldsymbol\lambda\to-\boldsymbol\lambda$, which interchanges the direct and crossed final-cluster coordinates without changing the measure or the initial-state radial wave function.

\paragraph{Common pole renormalization.}
For one bare state $n$ with factorized channel couplings, a rank-one amplitude can be written as
\begin{equation}
\begin{aligned}
T_{\alpha\beta}^{(n)}(s)&=\frac{g_{n\alpha}^{\rm bare}g_{n\beta}^{\rm bare}}{D_n(s)},\\
D_n(s)&\simeq D_n'(s_{p,n})(s-s_{p,n}),\\
Z_n&=[D_n'(s_{p,n})]^{-1}.
\end{aligned}
\end{equation}
Here $D_n(s)$ is the dressed inverse propagator and $D_n'(s_{p,n})=dD_n/ds|_{s=s_{p,n}}$. Near the pole, $T_{\alpha\beta}^{(n)}(s)\simeq Z_n g_{n\alpha}^{\rm bare}g_{n\beta}^{\rm bare}/(s-s_{p,n})$, so $g_{n\alpha}^{\rm pole}=Z_n^{1/2}g_{n\alpha}^{\rm bare}$ with the same generally complex $Z_n$ for every channel of state $n$. Consequently $Z_4$ and $Z_5$ cancel separately in the cross-channel double ratio, yielding $R_g^{\rm pole}=R_g^{\rm bare}$ in the rank-one factorized limit. Channel-dependent vertex dressing, energy-dependent numerators, and mixing among multiple bare states need not factorize and can modify this relation.

\clearpage
\onecolumngrid
\setlength{\emergencystretch}{1.5em}
\hypertarget{suppstart}{}
\pdfbookmark[0]{Supplemental Material}{suppstartbm}
\begin{center}
{\large\bfseries Supplemental Material\par}
\smallskip
{\bfseries Node-Sensitive Decay Hierarchies in an All-Charm Tetraquark Radial Family\par}
\medskip
Bing-Dong Wan and Sheng-Qi Zhang
\end{center}
\setcounter{equation}{0}
\setcounter{figure}{0}
\setcounter{table}{0}
\renewcommand{\theequation}{S\arabic{equation}}
\renewcommand{\thefigure}{S\arabic{figure}}
\renewcommand{\thetable}{S\arabic{table}}
\renewcommand{\theHequation}{supp.\arabic{equation}}
\renewcommand{\theHfigure}{supp.\arabic{figure}}
\renewcommand{\theHtable}{supp.\arabic{table}}

\noindent\textit{Scope.} This Supplemental Material contains the definitions, derivations, and numerical checks needed to support the results of the Letter. It includes the radial-assignment scan, four-body overlap construction, Gaussian and exponential kernel comparisons, node-resolved mechanism analysis, partial-wave coefficient bounds, independent short-distance coefficient sensitivity, pole-renormalization derivation, production-identifiability test, and numerical-resolution and internal-consistency checks. Additional sensitivity studies, legacy spectroscopy scans, public-spectrum comparisons, and exploratory model variations are archived in the technical note accompanying the public code repository~\cite{AncillaryRepository}.

\FloatBarrier
\section{Hamiltonian and mass analysis}

The radial Schr\"odinger equation for the $cc$--$\bar c\bar c$ relative motion is
\begin{equation}
\left[-\frac{1}{2\mu}\frac{d^2}{dr^2}-\frac{\kappa}{\bar r}+\sigma\bar r\right]u_n=\epsilon_nu_n,
\qquad M_n=2m_D+\epsilon_n+V_0,
\label{eq:cornell_supp}
\end{equation}
where $\bar r=\sqrt{r^2+r_s^2}$, $r_s=0.03~\mathrm{GeV}^{-1}$, $m_D$ is the effective diquark mass, $\mu=m_D/2$, $\kappa$ is the Coulomb strength, $\sigma$ is the string tension, and $V_0$ is an additive offset. The 392-point scan is
\begin{equation}
m_D=3.05,3.10,\ldots,3.35~{\rm GeV},\quad
\kappa=0.35,0.40,\ldots,0.70,\quad
\sigma=0.10,0.12,\ldots,0.22~{\rm GeV}^2.
\end{equation}
For each point, $V_0$ is fixed by $X(6600)=6.593$~GeV from the CMS interference fit~\cite{CMS:2026tiu}. For an assignment of three radial levels $n_i$ to the three CMS masses, we define
\begin{equation}
{\rm RMS}=\left[\frac{1}{3}\sum_{i=1}^{3}\left(M_{n_i}^{\rm th}-M_i^{\rm CMS}\right)^2\right]^{1/2}.
\label{eq:rms_supp}
\end{equation}
The 80~MeV criterion is a tolerance for comparison, not a statistically derived confidence boundary. Cornell Model I ($H_{\rm I}$) has $(m_D,\kappa,\sigma)=(3.15~\mathrm{GeV},0.45,0.14~\mathrm{GeV}^2)$, while Cornell Model II ($H_{\rm II}$) has $(3.05~\mathrm{GeV},0.35,0.14~\mathrm{GeV}^2)$. Model II was selected to provide an alternative parameter set with the opposite hierarchy ordering under the same requirements; it is not a best fit or prevalence estimate.

Both use the regulated Cornell form
\begin{equation}
V_{\rm C}(r)=-\frac{\kappa}{\sqrt{r^2+r_s^2}}+\sigma\sqrt{r^2+r_s^2},\qquad r_s=0.03~\mathrm{GeV}^{-1}.
\label{eq:regulated_cornell}
\end{equation}
On the 1800-point grid, both satisfy $V_{\rm C}''(r)<0$ for every sampled $r\geq0.05~\mathrm{GeV}^{-1}$. Their largest curvatures in that region are $-1.55\times10^{-4}$ and $-1.20\times10^{-4}~\mathrm{GeV}^3$, respectively. After the common $2S$ anchor, the largest $2S$--$5S$ mass separation is 15.99~MeV.

\begin{table}[htbp]
\caption{Spectra and shape properties of the two Cornell potentials. Masses are given in GeV.}
\label{tab:physical_cornell_pair}
\begin{ruledtabular}
\begin{tabular}{lcccccc}
case & RMS [MeV] & $M_{2S}$ & $M_{3S}$ & $M_{4S}$ & $M_{5S}$ & $\max V''$ [$\mathrm{GeV}^3$] \\
\hline
$H_{\rm I}$ & 33.42 & 6.5930 & 6.9040 & 7.1628 & 7.3927 & $-1.55\times10^{-4}$ \\
$H_{\rm II}$ & 30.55 & 6.5930 & 6.8940 & 7.1487 & 7.3767 & $-1.20\times10^{-4}$ \\
\end{tabular}
\end{ruledtabular}
\end{table}

\begin{figure}[htbp]
\centering
\includegraphics[width=0.62\textwidth]{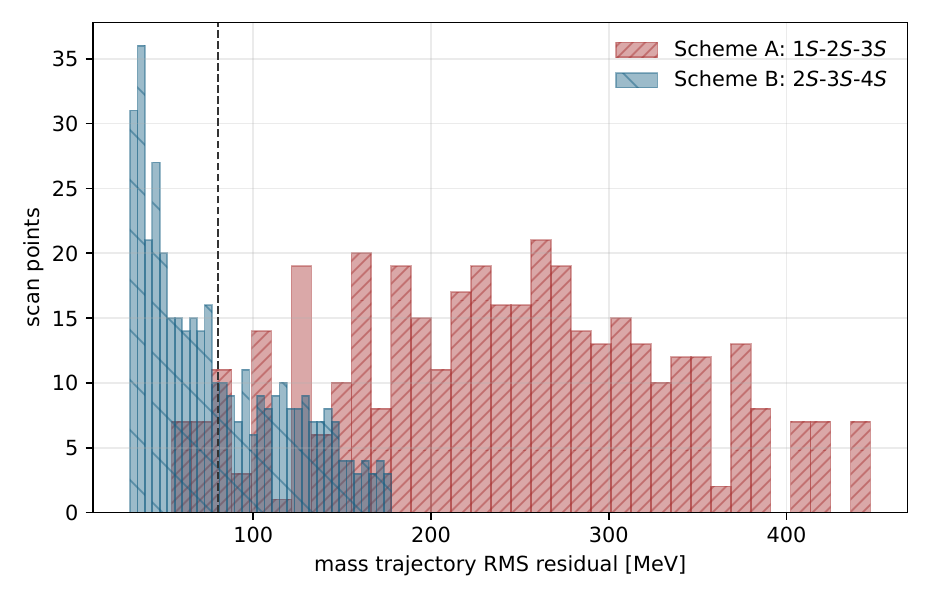}
\caption{Mass-RMS distributions for Scheme~A ($1S,2S,3S$) and Scheme~B ($2S,3S,4S$). The vertical dashed line marks the 80~MeV reference scale. The displayed fractions are occupancies of the adopted uniform parameter grid, not posterior probabilities or model weights.}
\label{fig:mass_rms_supp}
\end{figure}

\paragraph{Radial-assignment scan.}
For completeness, Fig.~\ref{fig:mass_rms_supp} compares the RMS distributions obtained from the same 392-point Cornell grid for the assignments $1S$--$2S$--$3S$ and $2S$--$3S$--$4S$. The latter assignment gives substantially smaller mass residuals over the sampled parameter grid. The displayed occupancies are properties of the adopted uniform grid and are not posterior probabilities or model weights. The $80~\mathrm{MeV}$ line is the tolerance used in the main text rather than a statistically derived confidence boundary.

\FloatBarrier
\section{Four-body overlap and topology}

Label the two charm quarks by $1,2$ and the two antiquarks by $3,4$. For equal constituent masses, the initial Jacobi coordinates are
\begin{equation}
\boldsymbol\rho=\mathbf r_1-\mathbf r_2,\qquad
\boldsymbol\lambda=\mathbf r_3-\mathbf r_4,\qquad
\mathbf R=\frac{\mathbf r_1+\mathbf r_2-\mathbf r_3-\mathbf r_4}{2}.
\end{equation}
For the direct topology $(13)(24)$, the final-state internal coordinates are
\begin{equation}
\mathbf r_B^{(13)(24)}=\mathbf R+\frac{\boldsymbol\rho-\boldsymbol\lambda}{2},
\qquad
\mathbf r_C^{(13)(24)}=\mathbf R-\frac{\boldsymbol\rho-\boldsymbol\lambda}{2},
\end{equation}
while for the crossed topology $(14)(23)$ they are
\begin{equation}
\mathbf r_B^{(14)(23)}=\mathbf R+\frac{\boldsymbol\rho+\boldsymbol\lambda}{2},
\qquad
\mathbf r_C^{(14)(23)}=\mathbf R-\frac{\boldsymbol\rho+\boldsymbol\lambda}{2}.
\end{equation}
The initial-state wave function is $\Psi_n=\phi_{cc}(\rho)\phi_{\bar c\bar c}(\lambda)\Phi_n(R)$. The internal diquark functions are normalized Gaussians, $\phi_{cc}(\rho)\propto\exp(-\beta_{cc}^2\rho^2/2)$ and $\phi_{\bar c\bar c}(\lambda)\propto\exp(-\beta_{cc}^2\lambda^2/2)$; the nominal compact-diquark inverse-length width is $\beta_{cc}=0.90$~GeV. For channel $\alpha$ with final charmonia $B,C$, the static overlap is the sum of the two rearrangements,
\begin{equation}
I_{n\alpha}^{\rm static}(R_0)=\sum_{t=(13)(24),(14)(23)}\int d^3\rho\,d^3\lambda\,d^3R\;\Psi_n T_{R_0}(R)\phi_B(r_B^t)\phi_C(r_C^t).
\end{equation}
The recoil-corrected partial-wave overlap is
\begin{equation}
I_{n\alpha}^{(\ell)}(p_{n\alpha};R_0)=\sum_t\int d^3\rho\,d^3\lambda\,d^3R\;\Psi_n T_{R_0}(R)\phi_B(r_B^t)\phi_C(r_C^t)j_\ell(p_{n\alpha}R_{BC}^t),
\end{equation}
where $T_{R_0}$ is defined in Eq.~\eqref{eq:finite_range_operator}, $p_{n\alpha}$ is the on-shell two-body momentum, $j_\ell$ is a spherical Bessel function, $\mathbf R_{BC}^{(13)(24)}=(\boldsymbol\rho+\boldsymbol\lambda)/2$, and $\mathbf R_{BC}^{(14)(23)}=(\boldsymbol\rho-\boldsymbol\lambda)/2$.

\begin{table}[htbp]
\caption{Representative recoil momenta and $p\sqrt{\langle R_{BC}^2\rangle}$. The $X_{\rm next}$ rows use the nominal illustrative mass $M_{5S}=7.433$~GeV; the final hierarchy calculations use the set-consistent $5S$ masses in Table~\ref{tab:core_result}.}
\label{tab:recoil_momenta}
\begin{ruledtabular}
\begin{tabular}{lccc}
Initial state & Final channel & $p$ [GeV] & $p\sqrt{\langle R_{BC}^2\rangle}$ \\
\hline
$X(6600)$ & $J/\psi J/\psi$ & 1.13 & 1.03 \\
$X(6900)$ & $J/\psi J/\psi$ & 1.46 & 1.33 \\
$X(7100)$ & $J/\psi J/\psi$ & 1.81 & 1.65 \\
$X_{\rm next}$ & $J/\psi J/\psi$ & 2.05 & 1.87 \\
$X_{\rm next}$ & $J/\psi\psi(2S)$ & 1.52 & 1.38 \\
\end{tabular}
\end{ruledtabular}
\end{table}

For the representative kinematics in Table~\ref{tab:recoil_momenta}, $p\sqrt{\langle R_{BC}^2\rangle}=1.03$--$1.87$, demonstrating that the recoil kernel $j_0(pR_{BC})$ cannot be neglected. In the final calculations, the $4S$ recoil momenta use the observed candidate mass $M_{4S}=7.173$~GeV, while the $5S$ recoil momenta use the set-consistent masses of the two Hamiltonians. This recoil correction accounts for finite relative momentum in the Jacobi rearrangement, but it is not a fully relativistic treatment of boosted charmonium wave functions or spin rotations.

\subsection{Color--spin--Fermi topology sign}

Let $|\mathcal C\rangle$ denote the initial color singlet $[cc]_{\bar{\mathbf 3}_c}[\bar c\bar c]_{\mathbf 3_c}$, with particles $1,2=c$ and $3,4=\bar c$. Its color recoupling to the two singlet pairings gives
\begin{equation}
\langle 1_{13}1_{24}|\mathcal{C}\rangle=\frac{1}{\sqrt{3}},\quad \langle 1_{14}1_{23}|\mathcal{C}\rangle=-\frac{1}{\sqrt{3}}.
\end{equation}
The crossed pairing $(14)(23)$ differs from the direct $(13)(24)$ by a fermion-exchange sign. Combined with the $S=2$ spin recoupling
\begin{equation}
\langle [(c_1\bar c_3)_1(c_2\bar c_4)_1]_{S=2}|[(c_1c_2)_1(\bar c_3\bar c_4)_1]_{S=2}\rangle=1,
\end{equation}
the effective topology sign is
\begin{equation}
I_{\rm spatial}^{\rm eff}=I_{13,24}+I_{14,23}.
\label{eq:topology_sign}
\end{equation}
For the internal $S$-wave $cc$ with $S_{cc}=1$, Pauli symmetry selects the color-antitriplet; color-sextet components are outside the state space.

The equality of the two spatial integrals follows independently from the variable transformation $\boldsymbol\lambda\to-\boldsymbol\lambda$: the integration measure and radial initial state are even in $\boldsymbol\lambda$, while the direct rearrangement distances and recoil separation map exactly onto the crossed ones. Paired calculations using the same Sobol points give $I_{13,24}-I_{14,23}$ consistent with this analytic identity for all 12 tested amplitudes. This numerical check concerns only the spatial integrals; the constructive physical sign in Eq.~\ref{eq:topology_sign} follows from the color--spin--Fermi recoupling above and is not inferred from the numerical equality.

\FloatBarrier
\section{Finite-range scalar kernels}

With $a\equiv J/\psi\psi(2S)$ and $b\equiv J/\psi J/\psi$, we write $|g_{n\alpha}^{\rm bare}|^2=K_{n\alpha}|I_{n\alpha}^{(0)}|^2$, where $K_{n\alpha}$ collects the channel normalization, color--spin recoupling, and short-distance factors outside the spatial overlap. The coupling double ratio in the stated scalar-overlap model is
\begin{equation}
R_g^{\rm bare}=\frac{|g^{\rm bare}_{5a}|^2/|g^{\rm bare}_{4a}|^2}{|g^{\rm bare}_{5b}|^2/|g^{\rm bare}_{4b}|^2},
\qquad \tau_g\equiv\ln R_g^{\rm bare}.
\label{eq:rg_tau_supp}
\end{equation}
Thus $\tau_g<0$ and $\tau_g>0$ denote the two sides of the factorized-coupling reference $R_g^{\rm bare}=1$, defined by $K_{4\alpha}=K_{5\alpha}$ in each final channel. This reference is not a phase or symmetry result, and the sign classifies only the bare-coupling hierarchy. A constituent overlap is classified as numerically resolved when $|I|>3\delta I$; otherwise its ratio is not reported, where $\delta I$ is the scrambled-Sobol numerical standard error. In the identity-kernel limit, the high-statistics quasi-Monte Carlo Cornell Model I reference calculations are
\begin{equation}
R_g^{\rm bare}=0.15882\ (\text{C2}),\qquad 0.05264\ (\text{C3}),
\end{equation}
with $M_{5S}=7.3927$~GeV and $\tau_g=-1.8400\pm0.2587$ and $-2.9443\pm0.1604$. These are scrambled-Sobol numerical standard errors, not physical confidence intervals.

The C2 and C3 charmonium sets have $(m_c,\kappa_c,\sigma_c)=(1.48~\mathrm{GeV},0.49,0.17~\mathrm{GeV}^2)$ and $(1.50~\mathrm{GeV},0.52,0.18~\mathrm{GeV}^2)$, respectively.

\subsection{Gaussian kernel and identity limit}

The Gaussian scalar transition family multiplies the initial-state wave function by
\begin{equation}
T_{R_0}(R)=\exp[-R^2/(2R_0^2)],\qquad T_{\infty}(R)=1.
\label{eq:finite_range_operator}
\end{equation}
The same $T_{R_0}$ is used for both Hamiltonians, all radial levels, and both final channels. Each point uses $2^{18}$ Sobol samples and eight independent scramblings. Table~\ref{tab:finite_range_hierarchy} shows that all 24 hierarchy evaluations at integer $R_0=5$--$10~\mathrm{GeV}^{-1}$ satisfy the constituent-amplitude numerical-resolution criterion and remain on opposite hierarchy sides for the two potentials. The minimum constituent-amplitude signal-to-noise ratio is 3.48. At $R_0=4~\mathrm{GeV}^{-1}$, Cornell Model I with C3 gives $\tau_g=0.004\pm0.073$, so the hierarchy is not resolved there and no claim is made below $5~\mathrm{GeV}^{-1}$. The interval $R_0=5$--$10~\mathrm{GeV}^{-1}$ is therefore a bounded comparison within the sampled finite-range Gaussian kernel family, not an assertion for arbitrary scalar kernels.

\begin{table}[htbp]
\caption{High-statistics finite-range hierarchy calculation. Errors are scrambled-Sobol numerical standard errors. The identity-kernel limit is denoted by $\infty$.}
\label{tab:finite_range_hierarchy}
\begin{ruledtabular}
\begin{tabular}{ccccc}
$R_0$ [$\mathrm{GeV}^{-1}$] & $\tau_g(H_{\rm I}/{\rm C2})$ & $\tau_g(H_{\rm II}/{\rm C2})$ & $\tau_g(H_{\rm I}/{\rm C3})$ & $\tau_g(H_{\rm II}/{\rm C3})$ \\
\hline
5 & $-2.776\pm0.115$ & $1.079\pm0.085$ & $-3.045\pm0.096$ & $0.622\pm0.045$ \\
6 & $-2.380\pm0.144$ & $1.295\pm0.118$ & $-7.660\pm0.582$ & $0.687\pm0.058$ \\
7 & $-2.205\pm0.167$ & $1.471\pm0.148$ & $-5.499\pm0.225$ & $0.735\pm0.068$ \\
8 & $-2.108\pm0.184$ & $1.613\pm0.175$ & $-4.404\pm0.162$ & $0.771\pm0.076$ \\
9 & $-2.046\pm0.198$ & $1.727\pm0.197$ & $-3.942\pm0.151$ & $0.798\pm0.081$ \\
10 & $-2.005\pm0.208$ & $1.819\pm0.216$ & $-3.685\pm0.149$ & $0.819\pm0.086$ \\
$\infty$ & $-1.840\pm0.259$ & $2.348\pm0.346$ & $-2.944\pm0.160$ & $0.921\pm0.108$ \\
\end{tabular}
\end{ruledtabular}
\end{table}

\begin{table}[htbp]
\caption{High-statistics hierarchy values at $R_0=5~\mathrm{GeV}^{-1}$ and in the identity-kernel limit. The $\tau_g$ errors are scrambled-Sobol numerical standard errors. Every $\ell=0$ overlap entering the listed double ratios has ${\rm SNR}^{(0)}>5$.}
\label{tab:core_result}
\begin{ruledtabular}
\begin{tabular}{lccc}
Hamiltonian/charmonium set & $M_{5S}^{\rm th}$ [GeV] & $\tau_g(R_0=5~\mathrm{GeV}^{-1})$ & $\tau_g(\infty)$ \\
\hline
$H_{\rm I}$/C2 & 7.3927 & $-2.776\pm0.115$ & $-1.840\pm0.259$ \\
$H_{\rm II}$/C2 & 7.3767 & $1.079\pm0.085$ & $2.348\pm0.346$ \\
$H_{\rm I}$/C3 & 7.3927 & $-3.045\pm0.096$ & $-2.944\pm0.160$ \\
$H_{\rm II}$/C3 & 7.3767 & $0.622\pm0.045$ & $0.921\pm0.108$ \\
\end{tabular}
\end{ruledtabular}
\end{table}

\subsection{Dependence on the radial profile}

To separate the range of the Gaussian from its radial shape, we match an exponential profile to each Gaussian using the same root-mean-square radius. We use the nonnegative profile itself as the weight, $d^3R\,T(R)$. The Gaussian has rms radius $\sqrt{3}R_0$, so the matched exponential is
\begin{equation}
T_{\rm exp}(R)=\exp[-2R/R_0].
\end{equation}
We retain the same Hamiltonians, final-state wave functions, recoil prescription, and sampling statistics. Table~\ref{tab:exp_profile} reports the calculations archived in the ancillary package~\cite{AncillaryRepository}. All 24 values of $\tau_g$ are positive. With the exponential profile the ratio increases in Model I as well as in Model II. Matching the rms radius alone therefore does not preserve the opposite trends.

\begin{table}[htbp]
\caption{Calculated $\tau_g$ for the exponential profile. The first column gives the range of the Gaussian with the same rms radius. Errors are numerical standard errors.}
\label{tab:exp_profile}
\begin{ruledtabular}
\begin{tabular}{ccccc}
$R_0$ [$\mathrm{GeV}^{-1}$] & $\tau_g(H_{\rm I}/{\rm C2})$ & $\tau_g(H_{\rm II}/{\rm C2})$ & $\tau_g(H_{\rm I}/{\rm C3})$ & $\tau_g(H_{\rm II}/{\rm C3})$ \\
\hline
5 & $0.164\pm0.016$ & $0.108\pm0.012$ & $0.151\pm0.011$ & $0.115\pm0.009$ \\
6 & $0.246\pm0.024$ & $0.126\pm0.018$ & $0.204\pm0.016$ & $0.127\pm0.012$ \\
7 & $0.361\pm0.034$ & $0.147\pm0.024$ & $0.271\pm0.021$ & $0.141\pm0.016$ \\
8 & $0.516\pm0.044$ & $0.171\pm0.029$ & $0.353\pm0.027$ & $0.157\pm0.020$ \\
9 & $0.724\pm0.057$ & $0.197\pm0.035$ & $0.450\pm0.033$ & $0.174\pm0.023$ \\
10 & $1.006\pm0.075$ & $0.224\pm0.040$ & $0.562\pm0.039$ & $0.191\pm0.026$ \\
\end{tabular}
\end{ruledtabular}
\end{table}

\FloatBarrier
\section{Node-resolved mechanism and sign-removal test}
\label{sec:node_resolved}

\begin{figure}[htbp]
\centering
\includegraphics[width=0.82\textwidth]{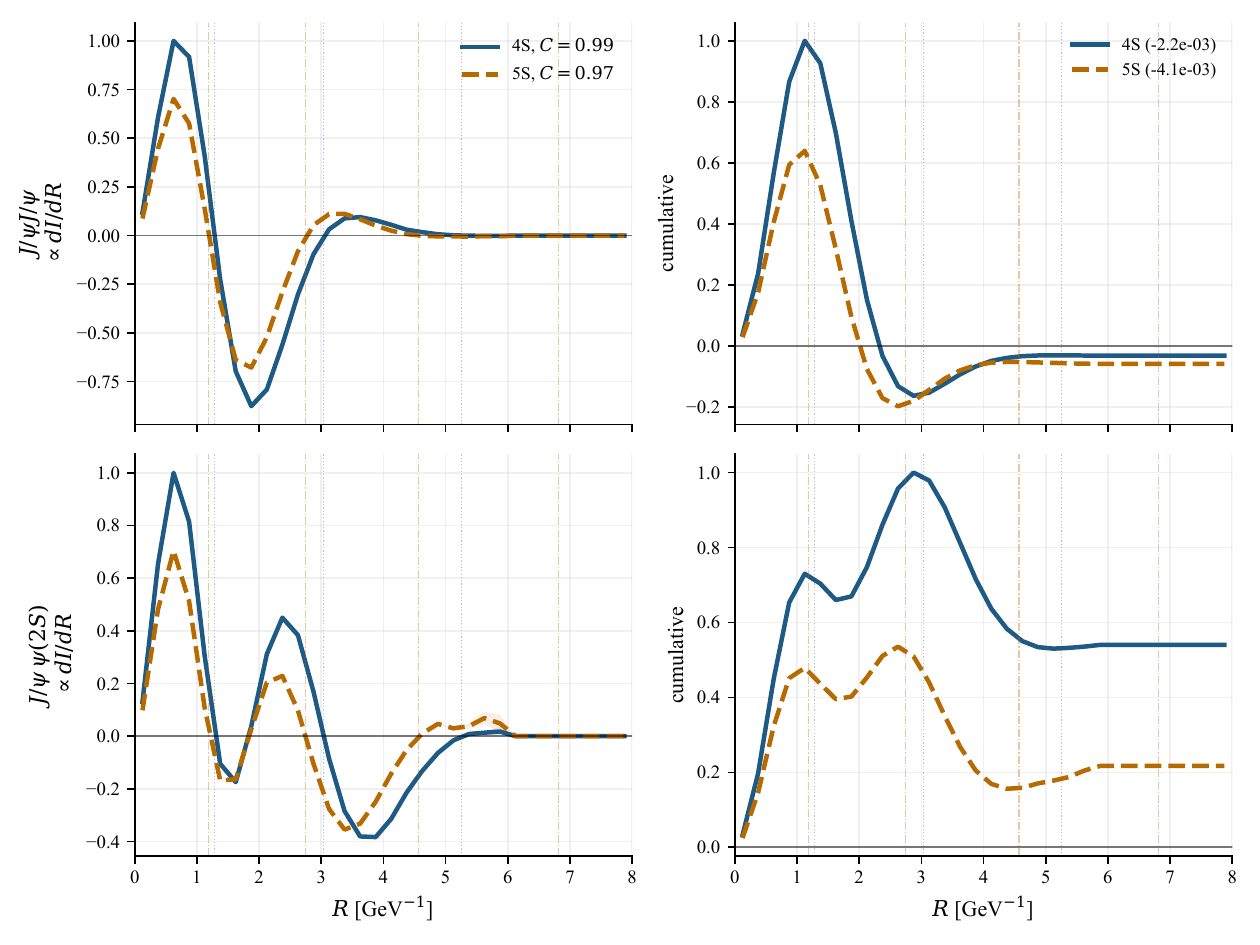}
\caption{Signed radial contributions and cumulative integrals for Cornell Model I with C3 at the identity-kernel limit. Curves are normalized panel by panel, while the cumulative legends give the unnormalized endpoints. Signed profiles are unsmoothed means over sixteen independently scrambled Sobol replicates in fixed $0.25~\mathrm{GeV}^{-1}$ bins; translucent bands denote $\pm1$ numerical standard error. The binning is for visualization only. Dashed lines mark nodes of the initial-state radial wave function; $f(R)=dI/dR$ is the signed radial integrand and $C=1-|\int f(R)dR|/\int|f(R)|dR$ is the cancellation index. The alternating radial-$5S$ lobe structure illustrates the radial-lobe interference entering the bare-coupling hierarchy.}
\label{fig:overlap_5s_4s_supp}
\end{figure}

For the Cornell I/II pair, we retain the relative Jacobi radius $R$ in every Sobol sample and partition the signed overlap at the nodes of the initial-state radial wave function $r_j$, with $r_0=0$ and $r_n=\infty$:
\begin{equation}
 I_{n\alpha}^{(j)}(R_0)=\int_{r_j}^{r_{j+1}}dR\,\mathcal I_{n\alpha}(R;R_0),
 \qquad I_{n\alpha}(R_0)=\sum_{j=0}^{n-1}I_{n\alpha}^{(j)}(R_0).
\label{eq:node_lobe_sum}
\end{equation}
Here $\mathcal I_{n\alpha}$ denotes the signed radial overlap after the remaining Jacobi variables have been integrated with the same final-state wave functions, recoil factor, transition kernel, and two rearrangement topologies as in the decay-overlap calculation. Thus Eq.~\eqref{eq:node_lobe_sum} is a decomposition of the decay-overlap amplitude, not a one-dimensional surrogate. The binned profiles in Fig.~\ref{fig:overlap_5s_4s_supp} are visualization only; the lobe integrals are evaluated directly from the sample-level $R$ partitions.

Fig.~\ref{fig:overlap_5s_4s_supp} shows the identity-kernel result, whereas Table~\ref{tab:node_lobes_c3_r5} and the representative mechanism analysis in the main text use $R_0=5~\mathrm{GeV}^{-1}$.

To compare the changes in the two channels, Table~\ref{tab:four_overlaps} gives both the $4S$ and $5S$ overlaps. We first compute the $5S$-to-$4S$ squared-overlap ratio in each channel before rounding. Dividing the result for channel $a$ by that for $b$ gives the double ratio in the main text.

\begin{table}[htbp]
\caption{Calculated C3 overlaps at $R_0=5~\mathrm{GeV}^{-1}$ in the common numerical normalization.}
\label{tab:four_overlaps}
\begin{ruledtabular}
\begin{tabular}{lrrrrrrr}
Model & $I_{4a}$ & $I_{5a}$ & $I_{4b}$ & $I_{5b}$ & $|I_{5a}/I_{4a}|^2$ & $|I_{5b}/I_{4b}|^2$ & $R_g^{\rm bare}$ \\
\hline
$H_{\rm I}$  & 231.48 & 98.63 & 4.82 & $-9.42$ & 0.1816 & 3.8133 & 0.0476 \\
$H_{\rm II}$ & 316.41 & 155.75 & 60.91 & 21.97 & 0.2423 & 0.1302 & 1.8617 \\
\end{tabular}
\end{ruledtabular}
\end{table}

Table~\ref{tab:node_lobes_c3_r5} gives all five node-delimited radial-$5S$ lobe contributions for the C3, $R_0=5~\mathrm{GeV}^{-1}$ calculation shown in the main text. Using the common phase convention $\Phi_{5S}(0)>0$, the first four are nonzero, while the remaining interval beyond the fourth node (the fifth radial lobe) is numerically negligible ($0.00$ at the displayed precision). The overall signs of the total amplitudes are convention dependent; the physical result is the different lobe cancellation and the resulting squared-overlap hierarchy. The two mass-compatible potentials shift both the node locations and the relative weights of the alternating lobes. In particular, the negative second lobe nearly cancels the first in $J/\psi J/\psi$, but does so differently in the two Cornell potentials; the $J/\psi\psi(2S)$ kernel reweights the same initial-state radial lobes differently.

\begin{table}[htbp]
\caption{Signed radial-$5S$ lobe contributions for C3 and $R_0=5~\mathrm{GeV}^{-1}$. The values use the common numerical normalization of the four-body overlap. $\mathcal L_j$ is the interval between successive nodes of the initial-state radial-$5S$ wave function; the final column is their signed sum evaluated before rounding the lobe entries. The outermost fifth-lobe contribution is numerically negligible ($0.00$ at the displayed precision).}
\label{tab:node_lobes_c3_r5}
\begin{ruledtabular}
\begin{tabular}{lrrrrrr}
case/channel & $\mathcal L_1$ & $\mathcal L_2$ & $\mathcal L_3$ & $\mathcal L_4$ & $\mathcal L_5$ & $I_{5\alpha}$ \\
\hline
$H_{\rm I}$/$J/\psi J/\psi$ & 173.98 & $-213.62$ & 31.38 & $-1.16$ & 0.00 & $-9.42$ \\
$H_{\rm I}$/$J/\psi\psi(2S)$ & 178.16 & 16.46 & $-110.20$ & 14.22 & 0.00 & 98.63 \\
$H_{\rm II}$/$J/\psi J/\psi$ & 199.94 & $-202.37$ & 25.27 & $-0.86$ & 0.00 & 21.97 \\
$H_{\rm II}$/$J/\psi\psi(2S)$ & 199.98 & 44.08 & $-99.94$ & 11.63 & 0.00 & 155.75 \\
\end{tabular}
\end{ruledtabular}
\end{table}

We additionally perform a sign-removal test using $|\Phi_{5S}|$: only the initial-state radial-$5S$ factor is replaced by $|\Phi_{5S}(R)|$; the initial-state radial-$4S$ factor, final-state wave functions, recoil factor, operator range, masses, topologies, samples, and seeds are kept fixed. This nonphysical modified-wave-function calculation is not an eigenstate and is not assigned a physical decay interpretation. The calculation tests whether the alternating signs of the initial-state radial wave function are necessary for the opposite hierarchy ordering. For the fully resolved finite-range calculation, Table~\ref{tab:node_flattened_control} shows that both Cornell Model II values with $\tau_g>0$ become negative after the replacement. Hence the replacement removes the opposite hierarchy ordering without changing the final-state nodes or recoil weighting.

\begin{table}[htbp]
\caption{Original hierarchy discriminator and the deliberately nonphysical sign-removal test using $|\Phi_{5S}|$ at $R_0=5~\mathrm{GeV}^{-1}$. Every constituent overlap in these four modified-wave-function calculations satisfies the same $3\delta I$ numerical-resolution criterion.}
\label{tab:node_flattened_control}
\begin{ruledtabular}
\begin{tabular}{lrr}
case & $\tau_g[\Phi_{5S}]$ & $\tau_g[|\Phi_{5S}|]$ \\
\hline
$H_{\rm I}$/C2 & $-2.776$ & $-9.901$ \\
$H_{\rm II}$/C2 & $1.079$ & $-7.776$ \\
$H_{\rm I}$/C3 & $-3.045$ & $-12.585$ \\
$H_{\rm II}$/C3 & $0.622$ & $-7.833$ \\
\end{tabular}
\end{ruledtabular}
\end{table}

The full verification covers the two potentials, C2 and C3, and the seven kernels $R_0=5,\ldots,10~\mathrm{GeV}^{-1}$ and $\infty$, for 28 node-resolved cases. In every case, summing the lobes reproduces an independently evaluated decay-overlap amplitude with maximum absolute difference $2.9\times10^{-12}$ in the common numerical normalization; the reconstructed $\tau_g$ values agree with the fixed finite-range scan to $1.1\times10^{-12}$. All constituent amplitudes remain numerically resolved, with minimum signal-to-noise ratio 3.48. Of the corresponding 28 sign-removal calculations, 19 are resolved and all 19 have $\tau_g<0$; the remaining nine are unresolved because the modified overlap itself is strongly cancelled. They are not used to extend the origin claim beyond the fully resolved $R_0=5$ demonstration. The lobe, cumulative, sign-removal, and independent overlap-verification tables are generated by \texttt{run\_node\_resolved\_diagnostic.py} and \texttt{verify\_node\_resolved\_diagnostics.py} in the ancillary package.

\FloatBarrier
\section{Allowed partial-wave content and bounded operator dependence}

The identity operator $T=\mathbf{1}$ conserves total quark spin $S$. With $\widehat J\equiv\sqrt{2J+1}$, the complete four-spin recoupling relation is
\begin{align}
&\langle [(s_1s_3)_{S_{13}}(s_2s_4)_{S_{24}}]_S|[(s_1s_2)_{S_{12}}(s_3s_4)_{S_{34}}]_{S'}\rangle \nonumber\\
&\quad=\delta_{SS'}\widehat S_{12}\widehat S_{34}\widehat S_{13}\widehat S_{24}
\begin{Bmatrix}
s_1&s_2&S_{12}\\
s_3&s_4&S_{34}\\
S_{13}&S_{24}&S
\end{Bmatrix},
\label{eq:spin_9j}
\end{align}
where the braces denote a Wigner $9j$ symbol.
For $S_{12}=S_{34}=S_{13}=S_{24}=1$ and initial total spin $S_i=2$, only the final total spin $S_f=2$ survives. The scalar identity model therefore produces the spectroscopic ${}^{2S+1}L_J={}^5S_2$ partial wave at leading order; this ${}^5S_2$ notation is unrelated to the radial $5S$ label used elsewhere. This is a property of that operator, not the complete $J^{PC}=2^{++}$ amplitude.

Parity requires even $\ell$. Coupling two vector spins to $J=2$ through $\ell\leq2$ gives the channels in Table~\ref{tab:operator_audit}. For identical $J/\psi J/\psi$, Bose symmetry excludes the antisymmetric $S=1$ spin state at even $\ell$. The nonidentical $J/\psi\psi(2S)$ channel has no such restriction.

\begin{table}[htbp]
\caption{Allowed partial-wave content through $\ell=2$ for an initial $2^{++}$ state decaying to two vector charmonia.}
\label{tab:operator_audit}
\begin{ruledtabular}
\begin{tabular}{lcc}
Final state & allowed waves through $\ell=2$ & scalar identity model \\
\hline
$J/\psi J/\psi$ & ${}^5S_2,{}^1D_2,{}^5D_2$ & ${}^5S_2$ \\
$J/\psi\psi(2S)$ & ${}^5S_2,{}^1D_2,{}^3D_2,{}^5D_2$ & ${}^5S_2$ \\
\end{tabular}
\end{ruledtabular}
\end{table}

The Jacob--Wick transformation used in the ancillary verification is
\begin{equation}
H_{\lambda_1\lambda_2}=\sum_{\ell S}\sqrt{\frac{2\ell+1}{2J+1}}
\langle \ell0,S\delta|J\delta\rangle
\langle1\lambda_1,1(-\lambda_2)|S\delta\rangle A_{\ell S},
\qquad \delta=\lambda_1-\lambda_2.
\end{equation}
Here $H_{\lambda_1\lambda_2}$ is the helicity amplitude, $\lambda_{1,2}$ are the vector-meson helicities, and $A_{\ell S}$ is the reduced amplitude with final total spin $S$ and relative orbital angular momentum $\ell$.
The $\ell\leq2$ Jacob--Wick submatrices have ranks three for $J/\psi J/\psi$ and four for $J/\psi\psi(2S)$, equal to the reduced-amplitude counts in Table~\ref{tab:operator_audit}. The finite $J=2$ basis also contains one ${}^5G_2$ amplitude; including it raises the ranks to four and five, matching the independent helicity counts. Thus Table~\ref{tab:operator_audit} lists all symmetry-allowed waves through $\ell=2$ but is not the full all-$\ell$ amplitude. None of this calculates the reduced amplitudes $A_{\ell S}$. In particular, replacing $j_0$ by $j_2$ supplies only the radial factor of a partial-wave expansion; the implemented integrand contains neither $Y_{2m}(\widehat R)$ nor a spin-angular tensor. It therefore does not specify the ${}^1D_2$, ${}^3D_2$, and ${}^5D_2$ amplitudes or their channel- and state-dependent coefficients.

\subsection{Dependence on bounded operator coefficients}

We quantify the coefficient dependence using the fixed scalar $I^{(0)}_{n\alpha}$ and radial-proxy $I^{(2)}_{n\alpha}$ values and define the angle-integrated strength
\begin{equation}
G_{n\alpha}=|c_{S,n\alpha}I^{(0)}_{n\alpha}|^2+
\sum_{D\in\mathcal A_\alpha}|d_{D,n\alpha}I^{(2)}_{n\alpha}|^2,
\label{eq:operator_envelope}
\end{equation}
where $\mathcal A_{J/\psi J/\psi}=\{{}^1D_2,{}^5D_2\}$ and $\mathcal A_{J/\psi\psi(2S)}=\{{}^1D_2,{}^3D_2,{}^5D_2\}$. The independent coefficient boxes are
\begin{equation}
|c_{S,n\alpha}|\in[1-\delta_S,1+\delta_S],\qquad
|d_{D,n\alpha}|\in[0,\kappa_D],
\end{equation}
with $\delta_S=0,0.1,0.2,0.3$ and $\kappa_D=0,0.25,0.5,1,2$. Orthogonal $\ell S$ waves are added incoherently. Monotonicity gives exact box extrema, so no Monte Carlo scan over coefficients is involved.

The assignment of the same scalar $j_2$ proxy to each independent $D$-wave structure is deliberately nondynamical. Equation~\eqref{eq:operator_envelope} therefore gives reproducible bounds under coefficient variations, not a physical $D$-wave calculation. It shows that, without a specified transition operator or justified relations among the reduced amplitudes, the scalar result cannot be promoted to an operator-independent statement.

\subsection{Independent short-distance coefficient sensitivity}

The scalar-overlap result imposes $K_{4\alpha}=K_{5\alpha}$ in each channel. To display the sensitivity to relaxing that assumption, let the residual real positive amplitude coefficients vary independently as
\begin{equation}
c_{n\alpha}\in[1-\delta,1+\delta],
\qquad
R_g^{\rm bare}(\mathbf c)=R_{g,0}^{\rm bare}
\left(\frac{c_{5a}c_{4b}}{c_{4a}c_{5b}}\right)^2,
\label{eq:short_distance_coefficients}
\end{equation}
where $R_{g,0}^{\rm bare}$ is the unperturbed value. Monotonicity gives the exact box extrema and the first contact with unity,
\begin{equation}
R_{g,\min/\max}^{\rm bare}=R_{g,0}^{\rm bare}
\left(\frac{1\mp\delta}{1\pm\delta}\right)^4,
\qquad
\delta_{\rm crit}=\frac{|(R_{g,0}^{\rm bare})^{1/4}-1|}
{(R_{g,0}^{\rm bare})^{1/4}+1}.
\label{eq:short_distance_extrema}
\end{equation}
Table~\ref{tab:short_distance_stress} uses the final Cornell I/II values in the identity-kernel limit $T_\infty=1$. These coefficient boxes define neither a probability distribution nor a total theory uncertainty, and the listed thresholds should not be generalized to the finite-range kernels.

\begin{table}[htbp]
\caption{Independent short-distance coefficient sensitivity for the final Cornell I/II calculations in the identity-kernel limit. $R_{g,\rm edge}^{\rm bare}(5\%)$ is the edge nearest unity under independent $5\%$ amplitude-coefficient variations.}
\label{tab:short_distance_stress}
\begin{ruledtabular}
\begin{tabular}{lccc}
Configuration & $R_{g,0}^{\rm bare}$ & $R_{g,\rm edge}^{\rm bare}(5\%)$ & $\delta_{\rm crit}$ \\
\hline
$H_{\rm I}$/C2 & 0.15882 & 0.2370 & 22.6\% \\
$H_{\rm I}$/C3 & 0.05264 & 0.07855 & 35.2\% \\
$H_{\rm II}$/C2 & 10.469 & 7.015 & 28.5\% \\
$H_{\rm II}$/C3 & 2.512 & 1.683 & 11.5\% \\
\end{tabular}
\end{ruledtabular}
\end{table}

\subsection{Width normalization and phase-space factors}

Since $j_\ell(pR)\sim(pR)^\ell$ near threshold, the spatial overlap $I^{(\ell)}\sim p^\ell$. The width
\begin{equation}
\Gamma_\ell=K_\alpha\,p\,|I^{(\ell)}|^2
\end{equation}
uses a channel factor $K_\alpha$ that collects color-spin, normalization, and short-distance factors. The stated scalar-overlap model imposes factorized couplings, $K_{4\alpha}=K_{5\alpha}$ for each channel; the independent-coefficient bounds above relax this equality. It naturally gives $\Gamma_\ell\sim p\cdot p^{2\ell}=p^{2\ell+1}$. No additional $p^{2\ell}$ factor is needed. Numerical verification confirms $|I^{(2)}/I^{(0)}|\propto p^2$ for small $p$.

In this normalization the width double ratio is
\begin{equation}
R_\Gamma\equiv\frac{\Gamma_{5a}/\Gamma_{4a}}{\Gamma_{5b}/\Gamma_{4b}}=D_{\rm ps}R_g^{\rm bare},
\qquad D_{\rm ps}\equiv\frac{p_{5a}/p_{4a}}{p_{5b}/p_{4b}}.
\end{equation}
With $M_{4S}=7.173~\mathrm{GeV}$, the model-specific $5S$ masses in Table~\ref{tab:physical_cornell_pair}, and the final-state masses $M_{J/\psi}=3.096900~\mathrm{GeV}$ and $M_{\psi(2S)}=3.68610~\mathrm{GeV}$ used in the ancillary code~\cite{AncillaryRepository}, the two-body momenta give $D_{\rm ps}=1.130$ for Model I and $1.122$ for Model II.

\FloatBarrier
\section{Pole renormalization and extraction conditions}

The experimental quantity proposed in the main text should be extracted from a simultaneous coherent amplitude fit to the $J/\psi J/\psi$ and $J/\psi\psi(2S)$ spectra. For $T_{\alpha\beta}\sim g^{\rm pole}_{n,\alpha}g^{\rm pole}_{n,\beta}/(s-s_{p,n})$, the coupling double ratio is
\begin{equation}
R_g^{\rm pole}=\frac{|g^{\rm pole}_{5,a}|^2/|g^{\rm pole}_{4,a}|^2}{|g^{\rm pole}_{5,b}|^2/|g^{\rm pole}_{4,b}|^2}.
\end{equation}
It is insensitive to an overall production normalization only if the source amplitude factorizes from the decay residue in the same way for both channels. Shared pole positions alone do not guarantee identifiability. Fits must therefore test state- and channel-dependent production, alternative backgrounds, efficiencies, interference phases, and the shared-pole and production-factorization assumptions. Nonfactorizing vertices and multistate mixing can alter the extracted double ratio and are not determined by the overlap calculation.

\subsection{Common propagator renormalization}

For one bare state with factorized channel couplings, a rank-one Flatt\'e amplitude has
\begin{equation}
T_{ij}(s)=\frac{g_i g_j}{D(s)},\qquad
D(s)=m_0^2-s-\sum_k g_k^2\Pi_k(s),
\end{equation}
where $m_0$ is the bare mass and $\Pi_k(s)$ is the channel-$k$ self-energy function.
Near a simple pole $s_p$, $D(s)=D'(s_p)(s-s_p)+\cdots$, so
\begin{equation}
T_{ij}(s)\simeq\frac{Z\,g_i g_j}{s-s_p},\qquad Z=[D'(s_p)]^{-1}.
\end{equation}
The same generally complex $Z$ multiplies every channel residue of that state. Writing $g^{\rm pole}_{n,i}=Z_n^{1/2}g^{\rm bare}_{n,i}$ therefore gives
\begin{equation}
\frac{|g^{\rm pole}_{n,a}|^2}{|g^{\rm pole}_{n,b}|^2}
=\frac{|g^{\rm bare}_{n,a}|^2}{|g^{\rm bare}_{n,b}|^2},
\qquad R_g^{\rm pole}=R_g^{\rm bare}.
\end{equation}
Thus a rank-one propagator cannot generate channel-dependent $Z_i$ or establish $R_g^{\rm pole}<R_g^{\rm bare}$. Channel-dependent vertex dressing, energy-dependent numerators, and mixing among multiple bare states need not factorize this way and can change the double ratio. They are not calculated here, so the relation between a model bare ratio and an extracted physical ratio is conditional.

\subsection{Production-factor identifiability}

We test the production assumptions in a binned toy likelihood. The fitted line amplitudes have magnitudes $q_{n\alpha}$. For production factors shared between channels, $q_{n\alpha}=|P_n g^{\rm pole}_{n\alpha}|$. The toy uses a double ratio of magnitudes, $R=(q_{5a}/q_{4a})/(q_{5b}/q_{4b})$, so the squared-coupling convention of the Letter gives $R_g^{\rm pole}=R^2$. With shared production factors the profiled deviance has a unique minimum. For an Asimov sample with $R_{\rm inj}=0.503714$, we recover $R_{\rm fit}=0.503741$.

If each channel--state pair has an independent production factor, rescaling a coupling and inversely rescaling its production factor leave the line amplitude unchanged. At fixed line amplitudes the underlying coupling double ratio is then arbitrary. The likelihood is flat in that direction, even with unlimited statistics.

This toy tests algebraic identifiability. It does not determine experimental sensitivity. For the shared-production fit, the curvature is the second derivative of the profiled deviance with respect to $\ln R$ at its minimum.

\begin{table}[htbp]
\caption{Production toy with $R$ defined from coupling magnitudes. In the shared-production fit $R_g^{\rm pole}=R^2$. The curvature refers only to the toy likelihood.}
\label{tab:production_toy}
\begin{ruledtabular}
\begin{tabular}{lcccc}
Production model & injected $R$ & recovered $R$ & curvature & status \\
\hline
shared, state dependent (Asimov) & 0.503714 & 0.503741 & 90.94 & identifiable \\
independent channel--state & --- & arbitrary & 0 (flat) & non-identifiable \\
\end{tabular}
\end{ruledtabular}
\end{table}

\FloatBarrier
\section{Numerical resolution and internal consistency}

The final high-statistics Cornell I/II finite-range scan has a minimum constituent-amplitude signal-to-noise ratio of 3.48 across all 24 hierarchy evaluations. The independent node-resolved reconstruction reproduces the decay-overlap amplitudes to $2.9\times10^{-12}$ in the common numerical normalization and the corresponding $\tau_g$ values to $1.1\times10^{-12}$. Further archived numerical checks are documented with the public code repository~\cite{AncillaryRepository}; none of these numerical measures is a physical uncertainty.

\end{document}